\documentclass[aps,reprint,superscriptaddress,showpacs,showkeys,amsmath,amssymb]{revtex4-2}

\usepackage[T1]{fontenc}
\usepackage[utf8]{inputenc}
\usepackage{textcomp}
\usepackage{multirow}
\usepackage{float}
\usepackage{color}
\usepackage{bm}
\usepackage{amsmath}
\usepackage{amssymb}
\usepackage{graphicx}

\usepackage{epstopdf}

\usepackage[breaklinks,colorlinks,bookmarks=false,citecolor=blue,linkcolor=red,urlcolor=blue]{hyperref}

\makeatletter

\usepackage{latexsym}
\usepackage[english]{babel}

\begin{document}

\title{Thermodynamics of the spin-$S$ Heisenberg antiferromagnet on the kagome lattice: Finite-size numerics and high-temperature series expansion}

\author{Taras~Hutak}
\affiliation{Yukhnovskii Institute for Condensed Matter Physics of the National Academy of Sciences of Ukraine,\\
	      Svientsitskii Street 1, 79011 L'viv, Ukraine}

\author{Johannes~Richter}
\affiliation{Institut f\"{u}r Physik, Otto-von-Guericke-Universit\"{a}t Magdeburg,
          P.O. Box 4120, 
          39016 Magdeburg, Germany}

\author{Heinz-J\"{u}rgen~Schmidt}
\affiliation{Fachbereich Mathematik, Informatik und Physik, Universit\"{a}t Osnabr\"{u}ck,\\
          Barbarastra\ss e 7, 
          49069 Osnabr\"{u}ck, Germany}

\author{J\"{u}rgen~Schnack}          
\affiliation{Fakult\"{a}t f\"{u}r Physik, Universit\"{a}t Bielefeld,
          Postfach 100131, 
          33501 Bielefeld, Germany}

\author{Taras~Krokhmalskii}
\affiliation{Yukhnovskii Institute for Condensed Matter Physics of the National Academy of Sciences of Ukraine,\\ 
	      Svientsitskii Street 1, 79011 L'viv, Ukraine}
          
\author{Oleg~Derzhko}
\email{derzhko@icmp.lviv.ua}
\affiliation{Yukhnovskii Institute for Condensed Matter Physics of the National Academy of Sciences of Ukraine,\\ 
	      Svientsitskii Street 1, 79011 L'viv, Ukraine}
\affiliation{Professor Ivan Vakarchuk Department for Theoretical Physics, 
	      Ivan Franko National University of L’viv,\\
          Drahomanov Street 12,
	      79005 L’viv, Ukraine}
          
\date{\today}

\begin{abstract}
We examine thermodynamic quantities for the kagome-lattice Heisenberg antiferromagnet with spin $S>1/2$. To this end, we use exact diagonalization and finite-temperature Lanczos method data for finite systems as well as high-temperature series expansion up to order 11 in $\beta=1/T$ and the entropy method. 
We focus on the temperature profiles of entropy, specific heat, and susceptibility.
In particular, we discuss how the temperature dependence of the specific heat $c(T)$ varies as the spin quantum number $S$ grows to the classical limit $S\to\infty$. 
\end{abstract}

\pacs{75.10.-b, 
75.10.Jm  
}

\keywords{quantum Heisenberg antiferromagnet, kagome lattice, specific heat}

\maketitle

\section{Introduction}
\label{sec1}

The spin-$S$ Heisenberg model with antiferromagnetic nearest-neighbor exchange coupling $J$ on the kagome lattice (KHAF) is a paradigmatic model in frustrated quantum magnetism, which attracts a lot of attention both from theoretical and experimental sides \cite{Lacroix2011,Khatua2023,Meng2026b}.
The spin value $S=1/2$ represents the pure quantum case, whereas $S\to\infty$ corresponds to the classical one. Thus, the spin value $S$ controls the role of quantum fluctuations which together with geometrical frustration and thermal fluctuations are known to produce intriguing properties of such a spin-lattice system. 
In what follows, we illustrate how some temperature characteristics of the KHAF depend on $S$ using two complementary techniques. 
Prior to that we briefly recall what is needed for our study.

There are plenty of papers concerning the ground-state properties of the KHAF.
It is commonly accepted that the ground state of the $S=1/2$ KHAF is a gapless spin liquid, although, there are several possible spin-liquid candidates, and the precise nature of the ground state is still under debate, see Refs.~\cite{Yan2011,Depenbrock2012,Iqbal2013,He2017}.
Various proposals have been suggested and examined for the ground state of the $S=1$ KHAF~\cite{Hida2000,Hida2001,Cai2009,Goetze2011,Li2014,Picot2015,Liu2015,Goetze2015,Changlani2015,Nakano2015,Li2015,Nishimoto2015,Ixert2015,Oitmaa2016,Picot2016,Morita2026}.
Although nonmagnetic, these proposals favor a valence-bond crystal order.
Among them are a hexagon-singlet solid state \cite{Hida2000}, a resonating Affleck-Kennedy-Lieb-Tasaki loop state \cite{Li2014}, or a simplex valence-bond crystal order favoring trimerization \cite{Cai2009,Liu2015,Changlani2015,Picot2015}.
The ground-state energy per site $e_0$ calculated by various methods can be found in Appendix~\ref{AA}. 
Most of the data lie within or close to the interval $[-1.41,-1.40]$ with $J=1$ being the energy scale. Furthermore, the $S=1$ KHAF is expected to be gapped, and the nonmagnetic excitations have a finite energy gap comparable to the one for the magnetic excitations. 
The value of the spin gap is estimated in the range $0.2-0.3$ \cite{Changlani2015}. 
The density-matrix renormalization group calculations of Ref.~\cite{Nishimoto2015} give the following estimates for the singlet-triplet gap: $\Delta_{s-t}=0.178\pm 0.005$ for the hexagon-singlet solid state and $\Delta_{s-t}=0.279\,7$ for the triangular valence-bond solid state.
For $S\ge 3/2$ a ground-state magnetic long-range order is expected to appear \cite{Goetze2011,Goetze2015,Oitmaa2016,Liu2016}.
It was argued that the $\sqrt{3}\times\sqrt{3}$ state is the ground state which, as always, melts at any non-zero temperature \cite{Liu2016}.
The ground-state energy for the $S=3/2$ KHAF can be found in Appendix~\ref{AA}. 
Finally, the classical ground states ($S\to\infty$) were discussed in Refs.~\cite{Chalker1992,Schmidt2017}. The set of all ground states is disordered, but as $T\to 0$, the entropy of fluctuations selects nematic correlations.

Capturing thermodynamic behavior of the KHAF in the whole temperature range is a hard problem.
Thus, for the $S=1/2$ KHAF an extra low-temperature peak or shoulder in the magnetic specific heat at the temperature about ten times smaller than $J$ is debated \cite{Elstner1994,Nakamura1995,Tomczak1996,Sindzingre2000,Misguich2005,Rigol2006,Rigol2007,Shimokawa2016,Schnack2018,Chen2018,Bernu2020}.
Besides, an enhanced magnetic susceptibility at low temperatures below half of $J$ was observed \cite{Schnack2018,Hotta2018}.
Finite-temperature properties of the $S=1$ KHAF have been examined very recently in Ref.~\cite{Morita2026} using the finite-temperature Lanczos method. The most characteristic feature observed there is a double-peak structure of the specific heat $c(T)$ for all considered cluster sizes, $N = 21$, 24, and 27. The magnetic susceptibility exhibits a broad maximum around $T/J\approx 0.4$ and then decreases rapidly at low temperatures. 
For the $S=3/2$ KHAF, the specific heat exhibits a $T^2$ behavior and the susceptibility approaches a finite constant as $T\to 0$ \cite{Liu2016}.
Finally, for the classical case $S\to\infty$, it is known that the specific heat with temperature decrease exhibits a maximum before it assumes the value $11/12$ at $T=0$ \cite{Chalker1992}, whereas the susceptibility reaches the value $\chi_0=1/6$ at $T=0$ \cite{Garcia-Adeva2001,Zhitomirsky2002}.

Concerning experiments, high quality crystals of herbertsmithite ZnCu$_3$(OH)$_6$Cl$_2$, in which the copper ions carrying spin one-half sit on a kagome lattice, were synthesized in 2005 \cite{Norman2016}.
Many more $S=1/2$ KHAF realistic materials are known nowadays.
This stimulates an interest in theoretical studies of the thermodynamics of the $S=1/2$ KHAF. It would be highly desirable to compare experiments with theory \cite{Norman2016,Mendels2016,Barthelemy2022,Ferrari2023,Heully-Alary2025,Jiang2026}.
However, for a precise explanation of finite-temperature measurements it is necessary to explore side effects unavoidably present in real crystals, see, e.g., Ref.~\cite{Bernu2020}.
Although, various magnetic kagome compounds with $S>1/2$ exist, see, e.g.,  Refs.~\cite{Awaga1994,Wada1997,Watanabe1998,Papoutsakis2002,Lawes2004,Behera2006,Matsushita2010,Miiller2011,Freedman2012,Hara2012,Connolly2018,Silverstein2018,Khatua2026} for the $S=1$ case and Refs.~\cite{Hagemann2001,Bono2004,Fak2008,Okuta2011,Okubo2017} for the $S>1$ case, there are only few theoretical papers on the finite-temperature properties of the corresponding KHAFs \cite{Liu2016,Mueller2018,Morita2026}. 
Let us also note that an effective low-energy theory of some $S=1/2$ Heisenberg systems may be related to the $S=1$ KHAF \cite{Ghosh2024,Yaremchuk2025} that provides yet another motivation for investigations of the thermodynamics of the $S>1/2$ KHAF.

In the present paper, we study the thermodynamics of the spin-$S$ KHAF, $S>1/2$, focusing on the entropy $s(T)$, the specific heat $c(T)$, and the susceptibility $\chi(T)$. 
Theoretical methods to study the thermodynamics of highly frustrated quantum Heisenberg antiferromagnets are rather limited.
Quantum Monte Carlo simulations are inapplicable because of the sign problem, exact diagonalization and finite-temperature Lanczos methods are limited to relatively small system sizes $N$ \cite{Laeuchli2011,Laeuchli2019,Schnack2018}, which become even smaller when $S>1/2$ since the Hilbert space dimension grows as $(2S+1)^N$, the numerical linked-cluster approach to quantum lattice models cannot access sufficiently low temperatures \cite{Rigol2006,Rigol2007}, whereas the second-order rotation-invariant Green’s-function method is too crude to reveal fine low-temperature features \cite{Mueller2018}. Furthermore, a raw high-temperature expansion being complemented by Pad\'{e} approximants is restricted to the temperature range above $T/J\sim 0.5$.
Here, we use as a main approach the entropy-method interpolation of high-temperature expansion, Refs.~\cite{Bernu2001,Misguich2005,Bernu2015}.
The key element of the entropy method is a clever procedure of interpolation between the known low- and high-temperature properties in the microcanonical ensemble which respects the sum rules constraining the specific heat \cite{Bernu2001,Misguich2005,Bernu2015,Schmidt2017a,Bernu2020,Derzhko2020,Grison2020,Gonzalez2022,Hutak2023,Hutak2024,Hutak2025}.
In addition to the entropy-method treatment, we perform numerical calculations for finite-size systems up to $N=21$ for $S=1$ and up to $N=18$ for $S=3/2$.
Our aim is to follow how the thermodynamic properties vary as the spin value $S$ increases from the pure quantum limit $S=1/2$ to the classical limit $S\to\infty$.

We conclude this section with introducing the model and notations.
We consider the kagome-lattice Heisenberg antiferromagnet with the Hamiltonian
\begin{eqnarray}
\label{01}
H = J\sum_{\langle nm\rangle} {\bm S}_n \cdot {\bm S}_m.
\end{eqnarray}
Here, the antiferromagnetic exchange coupling $J>0$ is set to unity, $J=1$, the sum runs over nearest-neighbor bonds on the kagome lattice, and ${\bm S}^2_n=S(S+1)$, $S=1/2,1,3/2,\ldots$ (in what follows, the largest considered value of $S$ is 4).
We set $\hbar=1$ and $k_{\rm B}=1$ throughout the paper.

In the rest of the paper, we first concisely explain the exploited methods (Section~\ref{sec2}) and then report the obtained results (Section~\ref{sec3}). We close with a brief summary (Section~\ref{sec4}). 
Two appendices contain some source information for the spin-$S$ KHAF as well as a comparative study of the spin-$S$ square-lattice Heisenberg antiferromagnet.

\section{Methods}
\label{sec2}

\subsection{Finite-temperature Lanczos method}
\label{sec2A}

The first approach of our study is the exact diagonalization and the finite-temperature Lanczos methods which allow to illustrate low-lying energy levels and temperature dependences $s(T)$, $c(T)$, and $\chi(T)$ for the finite-size $S=1$ and $S=3/2$ KHAF. To this end, we use clusters with $N=15$ ($S=3/2$), $N=18$ ($S=1,\,3/2$), and $N=21$ ($S=1$) with periodic boundary conditions imposed. 

The finite-temperature Lanczos method (FTLM) is explained in some detail in Refs.~\cite{Jaklic1994,Schnack2018,Morita2026}.
The key element is the approximation of the canonical ensemble average using a Monte-Carlo like representation for it, i.e., the sum over a complete set of $(2S+1)^N$ basis vectors inherent in the average is replaced by a much smaller sum over $R$ random vectors $\vert \nu\rangle$ for each symmetry-related subspace ${\cal H}(\gamma)$ of the Hilbert space, where except the conservation of total ${\cal S}^z=\sum_{n=1}^{N}S^z_n$ we also use the lattice symmetries of the Hamiltonian to decompose the full Hilbert space into mutually orthogonal subspaces labeled by $\gamma$. We denote by $N_{\gamma}$ the dimension of the $\gamma$ subspace, $N_{\gamma}={\rm dim}[{\cal H}(\gamma)]$. For each $\gamma$, the exponential of the Hamiltonian is then approximated by its spectral representation in a Krylov space spanned by the $N_L$ Lanczos vectors starting from the respective random vector $\vert\nu\rangle$. As a result, the FTLM representation of the average reads:
\begin{eqnarray}
\label{02}
\langle (\ldots)\rangle{=}\frac{1}{Z}
\sum_{\gamma=1}^{\Gamma}\frac{N_{\gamma}}{R}\sum_{\nu=1}^{R}\sum_{n=1}^{N_L}e^{-\frac{\epsilon_n^{(\nu)}}{T}}\left\vert\langle n(\nu)\vert\nu \rangle\right\vert^2(\ldots)_n^{(\nu)},
\nonumber\\
Z{=}\sum_{\gamma=1}^{\Gamma}\frac{N_{\gamma}}{R}\sum_{\nu=1}^{R}\sum_{n=1}^{N_L}e^{-\frac{\epsilon_n^{(\nu)}}{T}}\left\vert\langle n(\nu)\vert\nu \rangle\right\vert^{2}.
\,\,\,
\end{eqnarray}
Here, $\vert n(\nu)\rangle$ is the $n$th eigenvector of $H$ in the Krylov space with the corresponding energy $\epsilon^{(\nu)}_n$, whereas $Z$ is the canonical partition function. 

\begin{figure}
\begin{center}
\includegraphics[width=\columnwidth]{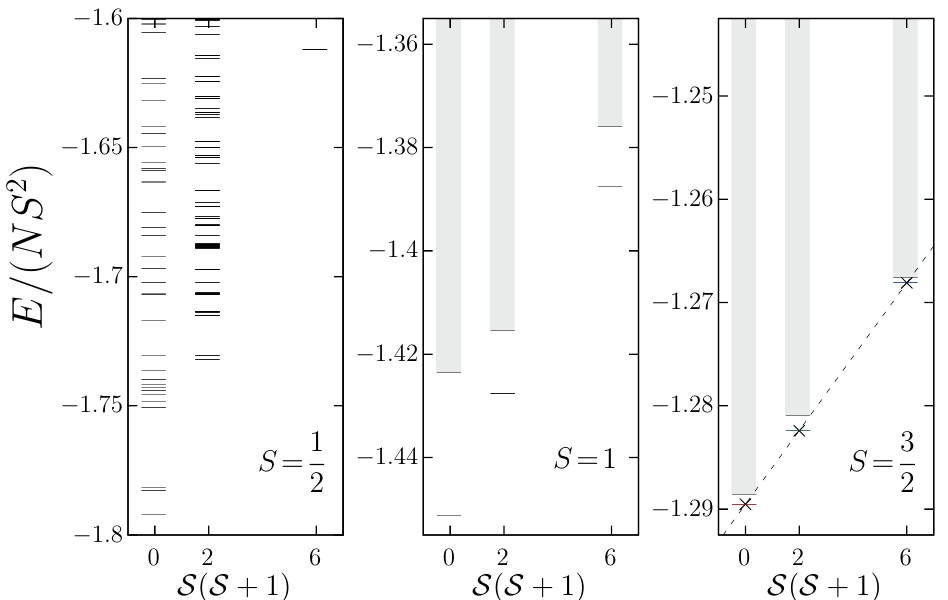}
\caption{Low-lying energy levels $E$ versus total spin squared $(\sum_{n=1}^N{\bm S}_n)^2={\cal S}({\cal S}+1)$ of the $N=18$ KHAF for (left) $S=1/2$, (middle) $S=1$, and (right) $S=3/2$. Note that for $S=1/2$ we present the exact spectrum, whereas for $S>1/2$ only the Lanczos spectrum (regions of higher-energy levels are denoted as gray stripes). For $S=3/2$ (right panel), the quasi-degenerate joint states in the subspaces with ${\cal S}= 0, 1,$ and 2 are colored in red, green, and blue, respectively.}
\label{figure01} 
\end{center}
\end{figure}

\begin{figure}
\begin{center}
\includegraphics[width=\columnwidth]{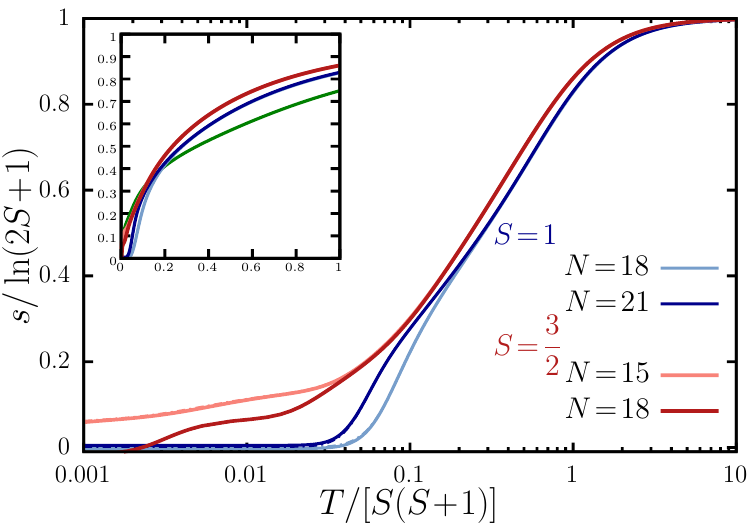}
\includegraphics[width=\columnwidth]{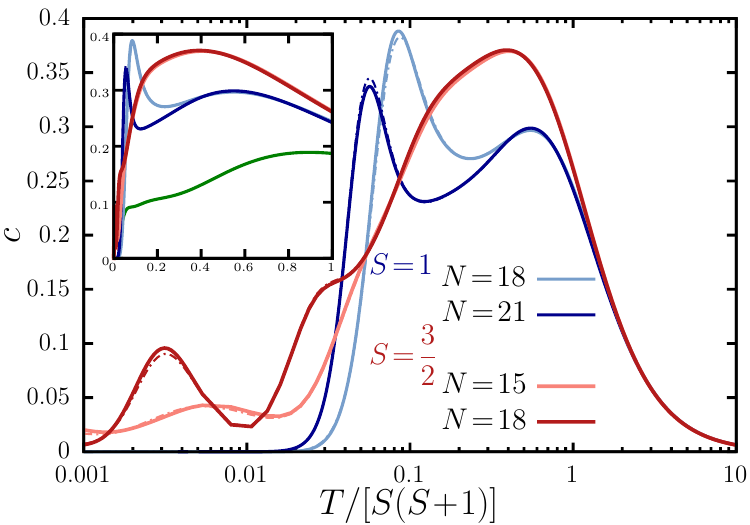}
\includegraphics[width=\columnwidth]{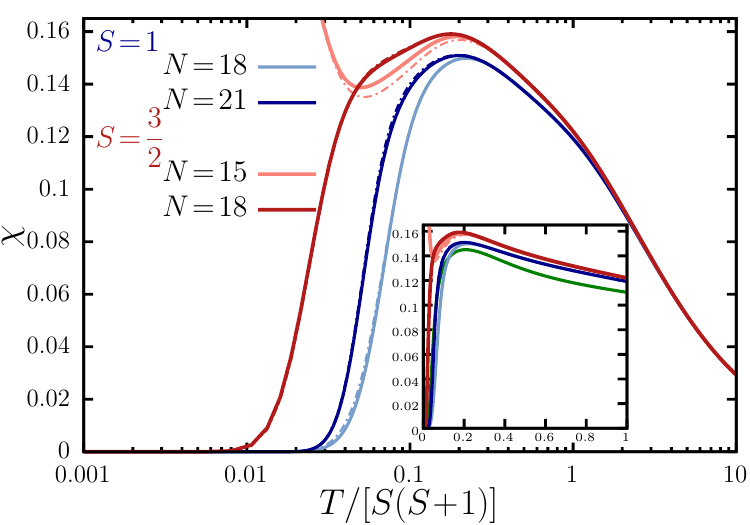}
\caption{Numerics for (top) $s(T)$, (middle) $c(T)$, and (bottom) $\chi(T)$ of the $S=1$ ($N=18,21$) and $S=3/2$ ($N=15,18$) KHAF. 
For $S=1$, solid lines correspond to $R=200$ ($N=18$), $R=50$ ($N=21$), dash-dotted lines correspond to $R=100$ ($N=18$), $R=10$ ($N=21$);
for $S=3/2$, solid lines correspond to $R=40$ ($N=15$), $R=20$ ($N=18$), dash-dotted lines correspond to $R=20$ ($N=15$), $R=16$ ($N=18$), see Sec.~\ref{sec2A}.
The insets present the same data in linear scale; besides, they contain results for the $S=1/2$ KHAF ($N=36$, green) for reference.}
\label{figure02} 
\end{center}
\end{figure}

Figures~\ref{figure01} and \ref{figure02} present our finite-size FTLM results.
The former figure reports the energy spectra (actually, pseudospectra of Lanczos energies for $S=1,\,3/2$) in the subspaces with low total ${\cal S}=0,1,2$. The latter figure reports the thermodynamic quantities (entropy, specific heat, and susceptibility).

With respect to low-energy spectra, we have to recall that a careful analysis of exact-diagonalization data on small clusters may give hints concerning long-range ordering (or not) in the thermodynamic limit \cite{Anderson1952,Lhuillier2001}. This was demonstrated for the $S=1/2$ Heisenberg antiferromagnet on the triangular lattice 
\cite{Bernu1992a,Bernu1992b,Bernu1994,Lecheminant1995} and the kagome lattice 
\cite{Bernu1993,Lecheminant1997,Waldtmann1998}.
Having only very few accessible KHAF clusters investigated by FTLM, we cannot perform a similar analysis for the $S>1/2$ cases. On the other hand, the nature of the ground state is not in the focus of our study: We only use the knowledge concerning this issue available in literature. But, as discussed below, our low-energy spectrum data agree with the existing suppositions.  

\subsection{High-temperature expansion and entropy method}
\label{sec2B}

The main method of our investigation is the high-temperature expansion (HTE) augmented further by the entropy-method interpolation which was elaborated for thermodynamically large spin systems without a finite-temperature phase transition in Refs.~\cite{Bernu2001,Misguich2005,Bernu2015,Bernu2020}.
First, we use the Magdeburg HTE code of Refs.~\cite{Schmidt2011,Lohmann2014}  \footnote{It is freely available at {\tt http://www.uni-magdeburg.de/jschulen/HTE/}.}, in an extended version up to $n$th order ($n=13$ for $S=1/2$ and $n=11$ for $S>1/2$) \footnote{Recently, an algorithm for calculating high-temperature expansion series of Heisenberg models in the thermodynamic limit, which accounts for the presence of a magnetic field, has been reported [L.~Pierre, B.~Bernu, and L.~Messio, High temperature series expansions of $S = 1/2$ Heisenberg spin models: Algorithm to include the magnetic field with optimized complexity, SciPost Phys. {\bf 17}, 105 (2024)]; however, this algorithm is restricted to the spin value $S=1/2$.}.
Thus, we compute the series of the specific heat (per site) $c(T)=\sum_{i=2}^nd_i\beta^i+{\cal {O}}(\beta^{n+1})$ ($d_1=0$) and the static uniform susceptibility (per site) $\chi(T)=\sum_{i=1}^{n}c_i\beta^i+{\cal {O}}(\beta^{n+1})$  with respect to the inverse temperature $\beta=1/T$. 
As a result, we have the following high-temperature series for the Helmholtz free energy (per site) for low magnetic fields $h$ ($g\mu_{\rm B}=1$)
\begin{eqnarray}
\label{03}
&& -\beta f(T,h)=
\frac{\ln Z(\beta,h,N)}{N}
\nonumber\\
&&\stackrel{\beta\to 0}{=}\ln\left(2S+1\right)+\sum_{i=2}^n\frac{d_i}{(i-1)i}\beta^i\!+\!{\cal {O}}(\beta^{n+1})
\nonumber\\
&&+\frac{1}{2}\beta\left(\sum_{i=1}^{n}c_i\beta^i\!+\!{\cal {O}}(\beta^{n+1})\right)h^2
\!+\!{\cal {O}}(h^4),
\end{eqnarray}
where $Z(\beta,h,N)$ is the canonical partition function.
HTE up to 10th order for arbitrary spin $S$ can be found in Appendix~B of Ref.~\cite{Lohmann2014}.
In the present paper, we use one more order: The coefficients $d_{11}$ and $c_{11}$ for $S=1,\,3/2,\,2,\,5/2,\,3,\,7/2$, and $4$ can be found in Appendix~\ref{AA}. 

The most straightforward way to extend the region of validity of the raw HTE is to construct simple Pad\'{e} approximants \cite{Lohmann2014}, which are rational functions where the numerator is a polynomial in $\beta$ of degree $u$ and the denominator one of degree $d$.
Our studies on the spin-$S$ KHAF used HTE up to 11th order.
Therefore, we may construct $[u,d](T)$, $u+d\le n=11$, and in what follows we show the close to diagonal Pad\'{e} approximants for $n=10$ and $n=11$: $[4,6](T)$, $[5,5](T)$, $[6,4](T)$ and  $[5,6](T)$, $[6,5](T)$.

However, as a key tool, we exploit the entropy method \cite{Bernu2001,Misguich2005,Bernu2015,Bernu2020} to interpolate between the high-temperature behavior given by the HTE and the presumed low-temperature behavior this way obtaining thermodynamic quantities over the full temperature range.
In a nutshell, we work in the microcanonical ensemble with the entropy (per site) as a function of the internal energy (per site) $s(e)$. 
We need, besides the known Maclaurin series for $s(e)$ up to order $n=11$, the ground-state energy per site $e_0$ and the behavior of the specific heat $c(T)$ as $T\to 0$ (either like $AT^{\alpha}$ or $\propto T^{-2}e^{-\Delta/T}$), which determines $s(e)$ as $e\to e_0$. 
[It is important to note here that the entropy method for gapped systems always assumes the exponent $-2$ in the power-law prefactor in front of the exponent. However, this power-law exponent may be different (see Refs.~\cite{Bernu2001,Schmidt2017a,Chubukov1994,Jolicoeur1994,Avers2021}), e.g., acquiring the value $-3/2$ for the Haldane chain, see Eq.~(4.8) in Ref.~\cite{Jolicoeur1994}. In such cases, the entropy method remains applicable with only small consequences of that inconsistency, like an inaccurate value of the gap $\Delta$ \cite{Bernu2001}.]
Then we interpolate an auxiliary function $G(e)$, which depends on the specific low-temperature behavior of $c(T)$ and  is uniquely related to $s(e)$, using Pad\'{e} approximants $[u,d](e)$, $u+d\le n=11$. Interestingly, the entropy method gives the values of $A$ or $\Delta$. According to Ref.~\cite{Bernu2020}, if $e_0$ is exact, the adopted low-temperature $c(T)$ is correct, and $n$ is sufficiently large, the approximate entropy-method specific heat $c_{\rm app}(T)$ for all $[u,d](e)$ is close to the exact one \footnote{This observation can be used to proceed even in the case when the ground state and low-energy excitations are unknown \cite{Bernu2020,Grison2020,Gonzalez2022,Hutak2024}.}. The described prescription can be straightforwardly extended in the presence of a magnetic field to obtain the susceptibility $\chi(T)$, however, $\chi_0\equiv\chi(T{=}0)$ is necessary as an extra input parameter if the low-energy excitations are gapless. 
We are not aware of calculations of $\chi_0$ for $S>1$ besides the rotation-invariant Green's-function method data \cite{Mueller2018} which, however, are not accurate enough to be used for interpolation. This is one of the problems that make it difficult to apply the entropy method to the determination of $\chi(T)$; see Secs.~\ref{sec3A} and \ref{sec3B}.

\begin{figure}
\begin{center}
\includegraphics[width=\columnwidth]{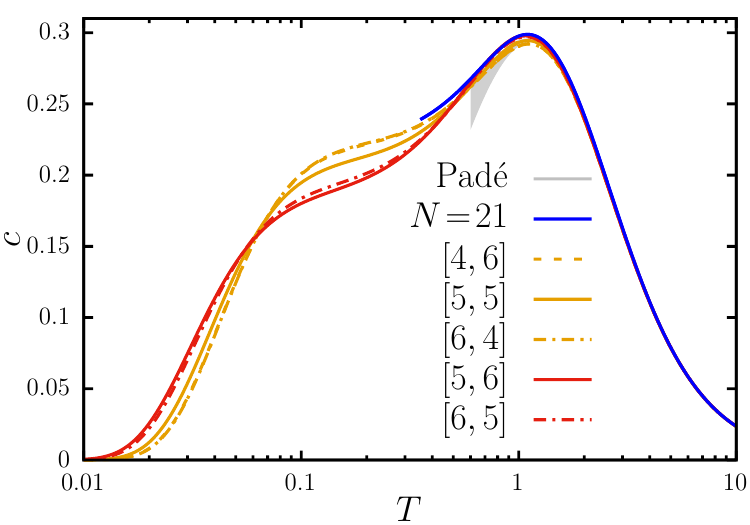}
\caption{Entropy-method results (orange and red) along with simple Pad\'{e} (gray) and finite-size (blue) data for $c(T)$ of the $S=1$ KHAF.
Entropy-method curves based on $[4,6](e)$, $[5,5](e)$, $[6,4](e)$, $[5,6](e)$, $[6,5](e)$, $e_0=-1.41$; simple Pad\'{e} approximants $[5,6](T)$ and $[6,5](T)$ forming the boundaries of the gray region are shown for $T\ge 0.6$; numerics for $N=21$ are shown for $T\ge 0.35$. Note that simple Pad\'{e} approximants and numerics can reproduce the main maximum of $c(T)$ but not a shoulder below it.}
\label{figure03} 
\end{center}
\end{figure}

\begin{figure}
\begin{center}
\includegraphics[width=\columnwidth]{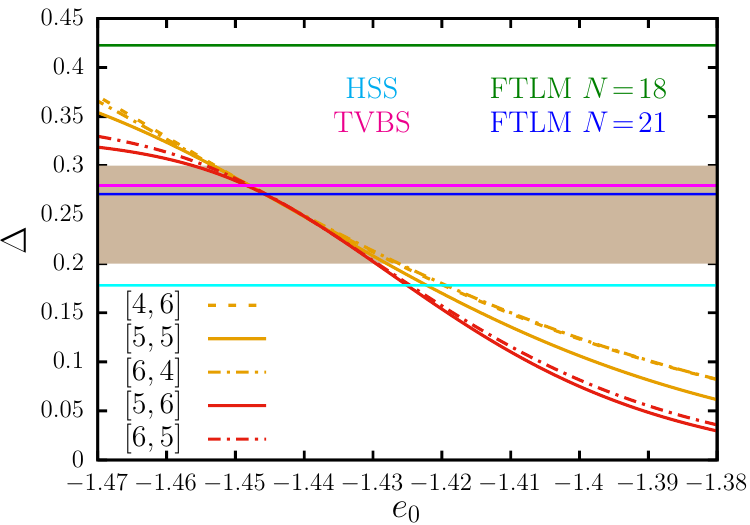}
\caption{Entropy-method results (orange and red) for the energy gap $\Delta$ versus the  assumed ground-state energy $e_0$ of the $S=1$ KHAF. We also show results for finite systems ($N=18$ and $N=21$), of density-matrix renormalization group  calculations (gray stripe) \cite{Changlani2015}, as well as results under the hypothesis of hexagonal-singlet solid (HSS) or triangular valence-bond solid (TVBS) ground state \cite{Nishimoto2015}.}
\label{figure04} 
\end{center}
\end{figure}

\begin{figure}
\begin{center}
\includegraphics[width=\columnwidth]{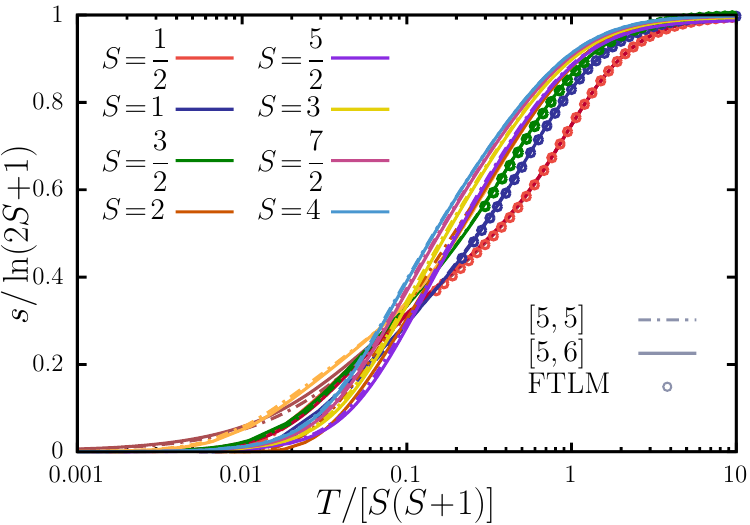} 
\includegraphics[width=\columnwidth]{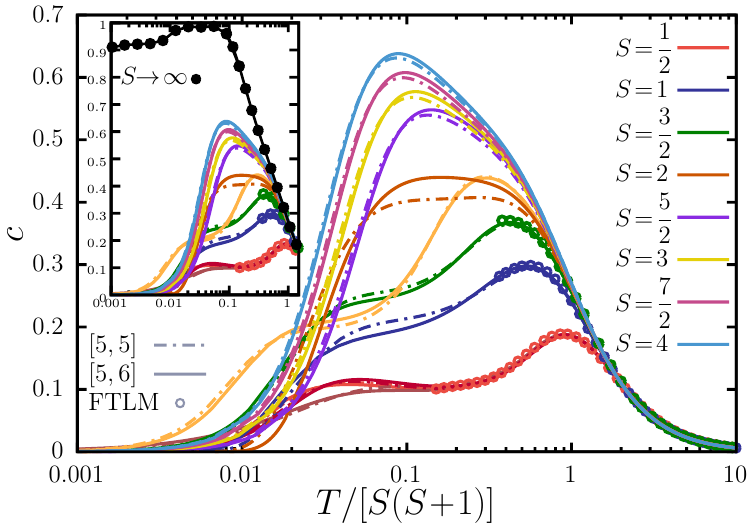} 
\caption{Top and bottom panels: $s(T)$ and $c(T)$ for the spin-$S$ KHAF within the entropy method using Pad\'{e} approximants $[5,5](e)$ (dash-dotted) and $[5,6](e)$ (solid) only. 
The values of $e_0$ are taken from the coupled-cluster method papers \cite{Goetze2011,Farnell2018}.
For $S>1$ the gapless spectrum with $\alpha=2$ is assumed,
besides for $S=2$ the gapped spectrum is assumed (dark orange),
whereas for $S=1$ the gapped spectrum is assumed.
For $S=1/2$ the three hues of red correspond to three assumptions: The gapless spectrum with $\alpha=1,2$ or the gapped spectrum; on the adopted scale, these curves are quite close to each other. 
Colored circles correspond to finite-size numerics for $S=3/2$ ($N=18$), $S=1$ ($N=21$), and $S=1/2$ ($N=36$).
In the inset, classical Monte Carlo data \cite{Gembe2023} are shown by black filled circles.}
\label{figure05} 
\end{center}
\end{figure}

\begin{figure}
\begin{center}
\includegraphics[width=\columnwidth]{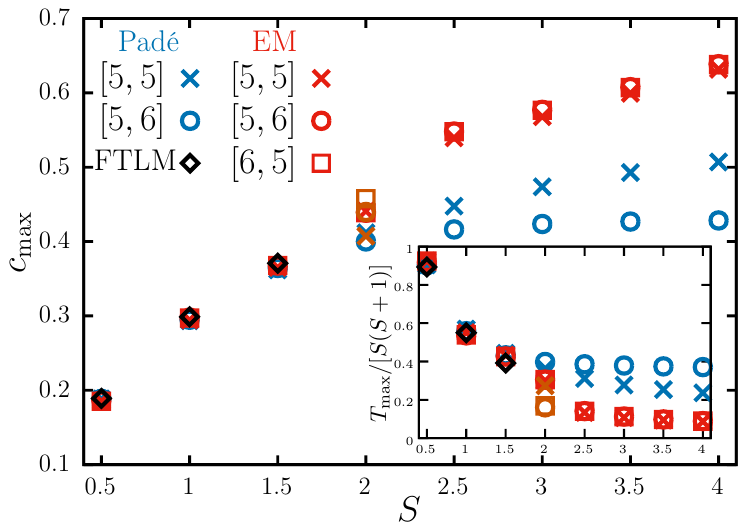}
\caption{Main maximum of the specific heat $c_{\max}=c(T_{\max})$ for the spin-$S$ KHAF obtained by various methods [entropy method (red and dark orange), simple Pad\'{e} approximation (blue), and numerics for $N=42$, $S=1/2$ \cite{Schnack2018}, $N=21$, $S=1$, and $N=18$, $S=3/2$ (black)]. Main panel: $c_{\max}$ versus $S$. Inset: $T_{\max}/[S(S+1)]$ versus $S$.}
\label{figure06}
\end{center}
\end{figure}

Figures~\ref{figure03}, \ref{figure04}, \ref{figure05}, and \ref{figure06} present  our HTE and entropy-method results. The first two figures concern the $S=1$ case (specific heat and energy gap), whereas the last two ones concern the $S\ge 1$ case (entropy and specific heat).

\section{Results and discussion}
\label{sec3}

\subsection{$S=1$}
\label{sec3A}

We begin with numerics for finite-size systems with $N=18$ and $N=21$, see Figs.~\ref{figure01} and \ref{figure02}.
Several observations are immediately evident.

Concerning the energy spectrum shown in Fig.~\ref{figure01}, even a quick glance at the three panels of Fig.~\ref{figure01} reveals a distinctive feature of the $S=1$ case: The ground state which lies in the singlet subspace with ${\cal S}=0$ is gapped and the low-lying excitations in both subspaces with ${\cal S}=0$ and ${\cal S}=1$ have comparable energies; the gap values are: $\Delta_{s-s}\approx0.497$ and $\Delta_{s-t}\approx0.423$.
Recall, however, that these data refer to finite systems of $N=18$ sites only.
For $N=21$ we have instead $\Delta_{s-s}\approx0.271$, and the second exited state is a singlet, too. The smaller gap $\Delta$ for $N=18$ and $N=21$ is reported in Fig.~\ref{figure04} (colored in green and blue, respectively).

Next, the $S=1$ results for thermodynamic quantities for different numbers of sites shown in Fig.~\ref{figure02} coincide above the temperature $T/[S(S+1)]$ approximately equals to 0.3 for $s(T)$, 0.4 for $c(T)$, or 0.25 for $\chi(T)$ indicating the confidence region.
Since the ground state for both $N=18$ and $N=21$ is a singlet, $s(T=0)=0$. Additionally, about 52\% of the maximum thermal entropy $\ln(2S+1)$ is realized already at $T/[S(S+1)]=0.3$. 
$c(T)$ has a low-temperature maximum, the position of which is size-dependent ($T/[S(S+1)]\approx 0.085$ for $N=18$ but $\approx0.055$ for $N=21$) and lies outside the confidence region. $\chi(T)$ illustrates a magnetically gapped spectrum, 
$\chi(T=0)=0$, but the position of the maximum ($T/[S(S+1)]\approx0.22$ for $N=18$ and $\approx0.20$ for $N=21$) is outside the confidence region. 
Lastly, having only two values $N=18$ and $N=21$ it is impossible to predict the  low-temperature behavior of $c$ and $\chi$ as $N\to\infty$, and thus numerics is inconclusive even for the $S=1$ case.

Lastly, our $N=18$ and 21 data agree with the recently obtained zero-field thermodynamic quantities $c(T)$ and $\chi(T)$ for the $N = 21, 24$, and 27 clusters \cite{Morita2026}. 
The author of Ref.~[23] attributed the sharp low-temperature peak of $c(T)$ to the formation of a valence-bond crystal state. Although the height of the low-temperature peak noticeably decreases as $N$ increases, its width also becomes narrower, that is not inconsistent with a finite-temperature phase transition. However, we believe these finite-temperature features may be finite-size effects since they show up outside the confidence region, cf. the sky-blue and blue curves in the middle panel of Fig. 2. Definitely, more small lattices have to be examined to reach more conclusive statements.

We pass to the entropy-method calculations, Figs.~\ref{figure03}, \ref{figure04}, and \ref{figure05}.
As said above, the HTE series up to 11th order (Ref.~\cite{Lohmann2014} and Appendix~\ref{AA}) for the model at hand is available. Furthermore, the required low-temperature properties are known: We may take for the ground-state energy, e.g., $e_0=-1.41$, see Appendix~\ref{AA}, and postulate gapped excitations.  
A short comment about the applicability of the entropy method is in order here. The ground-state is not known, but according to existing proposals may possess either broken discrete symmetry (e.g., the simplex valence-bond crystal \cite{Liu2015} is a symmetry-breaking state) or not (e.g., the hexagonal-singlet solid \cite{Nishimoto2015} is a non-symmetry-breaking state). In the former case, a discrete broken symmetry is restored as temperature increases and passes a phase transition point \cite{Morita2026}. Even then, the entropy method, although elaborated for a case without temperature-driven phase transitions, can provide some evidence of a critical behavior, too, see an example of the ferromagnetic Heisenberg model on the bcc lattice in Ref.~\cite{Bernu2015}. 
We also tested the entropy method for the square-lattice Ising model \cite{Onsager1944}: For this gapped system, building the specific heat $c(T)$ from, e.g., $[9,9](e)$, we observe a sharp peak at a  temperature about 4\% lower than $T_c=2/\ln(1+\sqrt{2})$. Therefore, we might hope to see some hints in the entropy-method curves of $c(T)$ if something is happening at finite temperatures, but this was not the case.

In Fig.~\ref{figure03} we report the entropy-method results (along with simple Pad\'{e} extrapolations and numerics) for $c(T)$ of the $S=1$ KHAF. 
As can be seen in this figure, the entropy-method curves agree with simple Pad\'{e} approximants and numerics in the high-temperature region. Below that, $c(T)$ exhibits a shoulder in the temperature range $T\approx0.06-0.3$.
Recall that for the $S=1/2$ KHAF, the entropy-method calculations under both assumptions, of a gapless spectrum with $c(T)\propto T^{\alpha}$, $\alpha=1,\,2$ as $T\to 0$ \cite{Misguich2005} or of a gapped spectrum \cite{Bernu2015}, yield an extra low-temperature maximum of $c(T)$ (see also the bottom panel of Fig.~\ref{figure05}).

Entropy-method interpolations for $\chi(T)$ (not shown here) provide less favorable outcomes \cite{Hutak2024b}. Thus, assuming as previously $e_0=-1.41$ and gapped exciations, we found rather poor agreement between various entropy-method curves for $\chi(T)$ \cite{Hutak2024b}, especially in comparison to $c(T)$ shown in Fig.~\ref{figure03}. To obtain more entropy-method curves $\chi(T)$ which are close to each other, one has to decrease the ground-state energy $e_0$ from the value $-1.41$ to the value $-1.44$; however, such a change of $e_0$ worsens the predictions for $c(T)$ \cite{Hutak2024b}.

To gain more insight into this issue, we discuss the energy gap of the $S=1$ KHAF.
In Fig.~\ref{figure04} we show the dependence of the entropy-method gap $\Delta$ as a function of the assumed ground-state energy $e_0$, see Ref.~\cite{Bernu2001}.
Setting $e_0=-1.41$, we get the gap value within the range $[0.11,0.15]$. 
Furthermore, we report in Fig.~\ref{figure04} the singlet-triplet (magnetic or spin) gap according to density-matrix renormalization group calculations, which lies in the range between $0.2$ and $0.3$ \cite{Changlani2015} along with the expected gaps for two suggested ground states, hexagon-singlet solid state and triangular valence-bond solid state \cite{Nishimoto2015}.
As follows from Fig.~\ref{figure04}, the entropy-method gap $\Delta=0.2$ appears if $e_0\approx -1.43$.
It is important to note that the entropy method does not distinguish the singlet-singlet gap $\Delta_{s-s}$ and the singlet-triplet gap $\Delta_{s-t}$ and yields the value of the smaller  energy gap, which governs the low-temperature behavior of the specific heat. Therefore, the entropy method may face a problem if the singlet-singlet (nonmagnetic) gap is smaller than the singlet-triplet gap: The former gap follows from the entropy-method calculations but the latter one, which is larger and not present in the entropy-method scheme, controls the low-temperature behavior of the susceptibility. We may speculate that, if, for the case under consideration, $\Delta_{s-s}$ is smaller than $\Delta_{s-t}$, it is not astonishing that the entropy-method output for $\chi(T)$ is worse than for $c(T)$. 
[It is important to keep in mind that our reasoning is based on the entropy-method results which use the HTE series up to the 11th order; and the resulting gap may be different for longer series.] 
A decrease of $e_0$ results in an increase of the energy gap, see Fig.~\ref{figure04}, and might improve the entropy-method output for $\chi(T)$. 
However, the problems with finding $\chi(T)$ within the entropy method may be more intricate as is illustrated for the $S=1/2$ and $S=1$ square-lattice Heisenberg antiferromagnets in Ref.~\cite{Hutak2024b}.

To summarize this subsection, neither numerics nor simple Pad\'{e} approximants can yield $c(T)$ and $\chi(T)$ below $T=0.5$. 
On the other hand, the entropy-method interpolation contains the correct low-temperature behavior of the model at hand and uses $n=11$ available terms of HTE series.  
It can predict $c(T)$ for the $S=1$ KHAF in the whole temperature range, although, in comparison with the $S=1/2$ case, with a smaller number of almost coinciding $c(T)$ curves. 
The predictions of the entropy method for $\chi(T)$ are less reliable, which may be related to singlet (nonmagnetic) lowest-energy excitations above the ground state with an energy gap.

\subsection{$S>1$}
\label{sec3B}

Now we pass to the cases with $S>1$ and begin with numerics for finite-size systems. Our FTLM study is restricted to the $S=3/2$ case.
Low-lying energy levels of the $N=18$ KHAF cluster reported in the right panel of Fig.~\ref{figure01} might agree with the emergence of long-range order as $N\to\infty$, see Refs.~\cite{Bernu1992a,Lhuillier2001}. In particular, for each ${\cal S}=0,1,2$ subspace, there exist quasi-degenerate joint states around a (dashed) line $E \propto {\cal S}({\cal S}+1)$ (in contrast to the $S=1/2$ case reported in the left panel).
Thus, in the subspaces with ${\cal S}=0,1,2$ there are sets of 4, 5, 9 levels containing the ground states, and the remaining levels have their energy only about 0.5\% higher than the ground-state energy. In the right panel of Fig.~\ref{figure01} the quasi-degenerate joint states in the subspaces with ${\cal S}=0,1$, and $2$ are colored in red, green, and blue, respectively.
Thermodynamic quantities $s(T)$, $c(T)$, and $\chi(T)$ presented in Fig.~\ref{figure02} for the $S=3/2$ KHAF clusters with $N=15,18$ exhibit differences in comparison to the $S=1$ case, however, the most drastic ones occur outside the confidence region. Besides, $\chi(T)$ for $N=15$ diverges as $T\to 0$ that is obviously related to the (doublet) ground state lying in the subspace ${\cal S}=1/2$.

Next we turn to the entropy-method calculations.
Since the ground state for $S\ge3/2$ likely possesses a magnetic long-range order, it is reasonable to assume a gapless spectrum and a quadratically vanishing specific heat $c(T)\propto T^2$ as $T\to 0$ for all $S\ge 3/2$. 
In view of Ref.~\cite{Picot2016}, where a spin-gapped phase (zero-magnetization plateau) was identified for $S=2$, we also assume a thermally activated specific heat in this case.
The values of $e_0$ are available from the coupled cluster method calculations \cite{Goetze2011}.
Although the values of $\chi_0$ may be taken, in principle, from the rotation-invariant Green's-function method calculations \cite{Mueller2018}, but in view of that (i) the latter approach is not precise enough and (ii) the entropy method faces some difficulties in obtaining $\chi(T)$ for gapples excitations too \cite{Hutak2024b}, we restrict ourselves in what follows to the specific heat $c(T)$.
Before presenting our findings, it might be worth to recall that 
(i) $S=3/2$ results were reported in Ref.~\cite{Liu2016} (but the curve $c(T)$ reported there hardly obeys the sum rule $\int_0^\infty{\rm d}Tc(T)/T=\ln(2S+1)$, see Fig.~4 in Ref.~\cite{Hutak2024b})
and
(ii) a number of reliable classical Monte Carlo simulations data for $c(T)$ and $\chi(T)$ for the case $S\to\infty$ were reported in Refs.~\citep{Chalker1992,Garcia-Adeva2001, Zhitomirsky2002,Zhitomirsky2008,Gembe2023}.
The specific heat for the classical KHAF is shown in the inset in Fig.~\ref{figure05} by black filled circles. 

In the following, we examined in some detail the entropy-method curves $c(T)$ for $S=3/2$, $S=2$, and $S=5/2$ using Pad\'{e} approximants $[u,d](e)$ to the 9th, 10th, and 11th orders series for the auxiliary function $G(e)$, see Sec.~\ref{sec2B} and Ref.~\cite{Hutak2024b}.
Below, we report as representative instances the 10th and 11th order Pad\'{e} approximants $[5,5](e)$ and $[5,6](e)$. As is evident from Figs.~\ref{figure05} and \ref{figure06}, the predictions based on $[5,5](e)$ and $[5,6](e)$ are in reasonably good agreement with each other. 
In the top and bottom panels of Fig.~\ref{figure05} we report $s(T)$ and $c(T)$ for several spin values up to $S=4$ to demonstrate how the pure quantum case ($S=1/2$) transforms into the classical one ($S\to\infty$) as $S$ grows. 
The upper panel of this figure shows how the entropy increases as temperature grows.
For high temperatures, the entropy $s$ versus temperature $T/[S(S+1)]$ varies monotonously with growing $S$ in contrast to low temperatures, where the pattern is rather intricate. This is in alignment with the temperature profiles of the specific heat $c(T)=T\partial s(T)/\partial T$ shown in the bottom panel of Fig.~\ref{figure05}.
As can be seen from this panel, 
for $S=1/2,\,1,\,3/2$ there are some low-temperature features (peak or shoulder) in the curves $c$ versus $T/[S(S+1)]$ in addition to the main peak; 
the case $S=2$ is marginal; 
and for $S=5/2,\,3,\,7/2,\,4$ there is only one main peak in the curves of the specific heat $c$ versus temperature $T/[S(S+1)]$.
Comparing the entropy-method outcomes $c(T)$ under the  assumption of the gapless spectrum (light orange) or the gapped spectrum (dark orange), one may conclude that the former curve drops out of a sequence of the $c(T)$ curves and therefore the entropy-method calculations may point to the gapped ground state of Ref.~\cite{Picot2016}.

Moreover, in Fig.~\ref{figure06} we illustrate how the main peak in the specific heat $c_{\max}=c(T_{\max})$ is modified as $S$ varies. Namely, we report the dependence of the height of the main maximum $c_{\max}$ (main panel) and its position $T_{\max}$ (inset) as functions of the spin value $S$. Besides the entropy method outcomes of $c_{\max}$ and $T_{\max}$ (colored in red and dark orange), we show the simple Pad\'{e} approximations (colored in blue), and numerics for $S=1/2,\,1,\,3/2$ (colored in black).
Again the spin value $S=2$ is a special one. 
As is seen in the inset, the position of the main peak $T_{\max}$ moves to lower $T/[S(S+1)]$ as $S$ increases from 1/2 to 3/2 and all methods yield almost identical predictions for that. When $S$ grows beyond 2, the main peak position $T_{\max}$  continues to decrease, however, the predictions from different methods are scattered. 
Similar trends occur for the main peak height of the specific heat $c(T_{\max})$, see the main panel. 

In summary, according to the entropy method, an extra low-temperature feature below the main maximum of $c(T)$ is present for $S=1/2,\,1,\,3/2$, but not for the larger spin values $S>2$.
Some observed features are similar to those obtained by simple Pad\'{e} approximations to HTE series \cite{Lohmann2014} and the rotation-invariant Green's-function method calculations \cite{Mueller2018} of $c(T)$ for the spin-$S$ KHAF. For example, according to Refs.~\cite{Lohmann2014,Mueller2018}, the position of the main maximum of $c(T)$ shifts towards lower values of $T/[S(S+1)]$ with increasing $S$, however, the role of low-lying excitations relevant for the low-temperature physics is beyond those approaches.
It is also instructive to compare Figs.~\ref{figure05} and \ref{figure06} to the corresponding results obtained using entropy-method interpolation, simple Pad\'{e} approximants, and quantum Monte Carlo simulations for the spin-$S$ square-lattice Heisenberg antiferromagnet (see Figs.~\ref{figure07} and \ref{figure08} in Appendix~\ref{AB}). For the square-lattice case, $s(T)$ and $c(T)$ curves vary very regularly as $S$ grows; for more details see Appendix~\ref{AB}.

\section{Summary}
\label{sec4}

The main challenge in describing the thermodynamics of the spin-$S$ KHAF is a lack of appropriate methods for the calculation of thermodynamic quantities for the whole temperature range. 
In the present paper, we use finite-size numerics restricted to $S=1,\,3/2$ and HTE series up to 11th order augmented by the entropy-method interpolation to obtain thermodynamic quantities of the spin-$S$ KHAF.
While the numerics yields results free of finite-size effects only at moderate and high temperatures, the entropy-method data linking low- and high-temperature regions yields thermodynamics over the full temperature range.
The presented finite-temperature results may provide benchmark data for measurements in spin-$S$ KHAF materials.
Our findings for the specific heat $c(T)$ of the spin-$S$ KHAF presented in the bottom panel of Fig.~\ref{figure05} illustrate a crossover between pure quantum ($S=1/2$) and classical ($S\to\infty$) behavior. In particular, the characteristic shoulder of $c(T)$ that occurs at low temperatures for $S=1/2$ disappears when $S>2$.

It is worth mentioning here a recent theory of a hidden energy scale in geometrically frustrated magnets suggested in Refs.~\cite{Popp2025,Ramirez2025,Zhu2025,Popp2026}. The hidden energy scale, which is significantly lower than the microscopic energy scale of spin interactions, manifests itself as a lower-temperature peak, well below the common (main) higher-temperature peak, in $c(T)$ \cite{Popp2025,Ramirez2025,Krokhmalskii2025}. With our study we may put forward a question about the role of the spin value $S$ in the hidden energy scale scenario for geometrically frustrated magnets.

\section*{Acknowledgments}

We commemorate our co-author Johannes Richter, who passed untimely and who had initiated this research.
O.~D. acknowledges the kind hospitality of the MPIPKS, Dresden in September-November of 2019 when this study was launched.
The authors would also like to acknowledge their collaboration with A.~Hauser and P.~M\"{u}ller during the early stages of the study. 
This project is funded by the National Research Foundation of Ukraine (2023.03/0063, Frustrated quantum magnets under various external conditions).
O.~D. thanks A.~Honecker, J.~Stre\v{c}ka, and K.~Karlov\'{a} for kind hospitality at the COOLMAG2025 Workshop Magnetic Cooling and Frustrated Magnetism, October 27th -- 29th, 2025, Ko\v{s}ice, Slovakia, and S.~Capponi for valuable discussions.
T.~H., T.~K., and O.~D. are thankful to the Armed Forces of Ukraine for protection since 2014, and especially since February 24, 2022. 

\appendix

\section{Reference materials: $e_0$ and high-temperature series for $S\ge 1$}
\label{AA}
\renewcommand{\theequation}{A\arabic{equation}}
\setcounter{equation}{0}

\begin{table}
\begin{centering}
\caption{The ground-state energy per site $e_0$ for the $S=1$ KHAF obtained by various methods
[exact diagonalization (ED) for various clusters of $N=18$ sites and $N=24$,
series expansion (SE) method assuming $\sqrt{3}{\times}\sqrt{3}$ or $q{=}0$ order,
nonperturbative linked-cluster expansion (NLCE),
density-matrix renormalization group (DMRG) algorithm,
tensor-network (TN) methods,
coupled-cluster method (CCM) assuming $\sqrt{3}{\times}\sqrt{3}$ or $q{=}0$ order,
hexagonal singlet solid (HSS) state,
resonating Affleck-Kennedy-Lieb-Tasaki loop (RAL) state,
triangular valence-bond solid (TVBS) state].
\label{tab1}}
\vspace{1mm}
\begin{tabular}{|c||c|}
\hline 
	   & $e_0/S^2$ ($S=1$) 
\tabularnewline
\hline 
\hline 
ED     & \shortstack{$-1.451\,10$ ($N\!=\!18$a), $-1.439\,26$ ($N\!=\!18$b) \cite{Changlani2015}; \\ $-1.426\,689\,4$ ($N\!=\!24$) \cite{Nakano2015}} 
\tabularnewline
\hline
SE     & $-1.395\,0$ ($\sqrt{3}{\times}\sqrt{3}$), $-1.390\,3$ ($q{=}0$) \cite{Oitmaa2016} 
\tabularnewline
\hline
NLCE   & $-1.411\,4$ \cite{Ixert2015} 
\tabularnewline
\hline 
DMRG   & \shortstack{$-1.410(2)$ \cite{Changlani2015}; \\ $-1.411\,1$, $-1.412\,2$ \cite{Nishimoto2015}} 
\tabularnewline
\hline 
TN     & $-1.411\,6(4)$ \cite{Liu2015} 
\tabularnewline
\hline 
CCM    & $-1.403\,1$ ($\sqrt{3}{\times}\sqrt{3}$), $-1.396\,5$ ($q{=}0$) \cite{Goetze2011} 
\tabularnewline
\hline
HSS    & \shortstack{$-1.36$ \cite{Changlani2015}; \\ $-1.360\,0$ \cite{Li2015}; \\ $-1.410\,95$ \cite{Nishimoto2015}} 
\tabularnewline
\hline
RAL    & $-1.383$ \cite{Li2014}
\tabularnewline
\hline
TVBS   & \shortstack{$-1.387\,1$ \cite{Li2015}; \\ $-1.391\,2\pm 0.002\,5$ \cite{Nishimoto2015}; \\ $-1.40$ \cite{Oitmaa2016}} 
\tabularnewline
\hline
\end{tabular}
\par\end{centering}
\end{table}

\begin{table}
\begin{centering}
\caption{The ground-state energy per site $e_0$ for the $S=3/2$ KHAF obtained by various methods
[series expansion (SE) method,
tensor-network (TN) methods,
coupled-cluster method (CCM)].
\label{tab2}}
\vspace{1mm}
\begin{tabular}{|c||c|}
\hline 
       & $e_0/S^2$ ($S=3/2$) 
\tabularnewline
\hline 
\hline 
SE     & $-1.2530$ ($\sqrt{3}{\times}\sqrt{3}$), $-1.2527$ ($q{=}0$) \cite{Oitmaa2016} \tabularnewline
\hline
TN     & $-1.265(2)$ \cite{Liu2016} 
\tabularnewline
\hline 
CCM    & $-1.2680$ ($\sqrt{3}{\times}\sqrt{3}$), $-1.2643$ ($q{=}0$) \cite{Goetze2011} \tabularnewline
\hline
\end{tabular}
\par\end{centering}
\end{table}

In Table~\ref{tab1} and Table~\ref{tab2} we collected the ground-state energies obtained by various authors for the case $S=1$ and $S=3/2$, respectively.
The coupled-cluster method ground-state energy can be found in Table~1 of  Ref.~\cite{Farnell2018}. 

Concerning the opposite limit of infinite temperature, HTE up to 10th order for arbitrary spin $S$ can be found in Appendix~B of Ref.~\cite{Lohmann2014}.
Here, we report the 11th order coefficients in HTE for the KHAF with $S=1,\,3/2,\,2,\,5/2,\, 3,\,7/2,\,4$.
We have
\begin{eqnarray}
\label{a1}
d_{11}{=}{-}\frac{76\,377\,321\,757}{66\,134\,880}J^{11},
\nonumber\\
c_{11}{=}\frac{49\,904\,041}{47\,239\,200}J^{10}
\end{eqnarray}
for $S=1$,
\begin{eqnarray}
\label{a2}
d_{11}{=}{-}\frac{6\,245\,386\,099\,381}{24\,772\,608}J^{11},
\nonumber\\
c_{11}{=}\frac{12\,298\,193\,957}{2\,211\,840}J^{10}
\end{eqnarray}
for $S=3/2$,
\begin{eqnarray}
\label{a3}
d_{11}=-\frac{625\,587\,268\,339}{151\,200}J^{11},
\nonumber\\
c_{11}=\frac{2\,863\,397\,370\,551}{1\,260\,000}J^{10}
\end{eqnarray}
for $S=2$,
\begin{eqnarray}
\label{a4}
d_{11}=\frac{10\,417\,179\,602\,755\,425\,863}{15\,479\,341\,056}J^{11},
\nonumber\\
c_{11}=\frac{17\,166\,356\,000\,458\,470\,419}{77\,396\,705\,280}J^{10}
\end{eqnarray}
for $S=5/2$,
\begin{eqnarray}
\label{a5}
d_{11}=\frac{90\,425\,361\,936\,437}{2\,520}J^{11},
\nonumber\\
c_{11}=\frac{7\,229\,967\,967\,257\,239}{793\,800}J^{10}
\end{eqnarray}
for $S=3$,
\begin{eqnarray}
\label{a6}	
d_{11}=\frac{1\,708\,825\,945\,895\,179\,243}{1\,966\,080}J^{11},
\nonumber\\
c_{11}=\frac{3\,104\,351\,513\,640\,540\,433}{14\,745\,600}J^{10}
\end{eqnarray}
for $S=7/2$, and
\begin{eqnarray}
\label{a7}
d_{11}=\frac{44\,103\,941\,566\,868\,273\,233}{3\,306\,744}J^{11},
\nonumber\\
c_{11}=\frac{53\,216\,684\,483\,872\,733\,269}{16\,533\,720}J^{10}
\end{eqnarray}
for $S=4$.

\section{Entropy-method results for the spin-$S$ Heisenberg antiferromagnet on the square lattice}
\label{AB}
\renewcommand{\theequation}{B\arabic{equation}}
\setcounter{equation}{0}

\begin{figure}
\begin{center}
\includegraphics[width=\columnwidth]{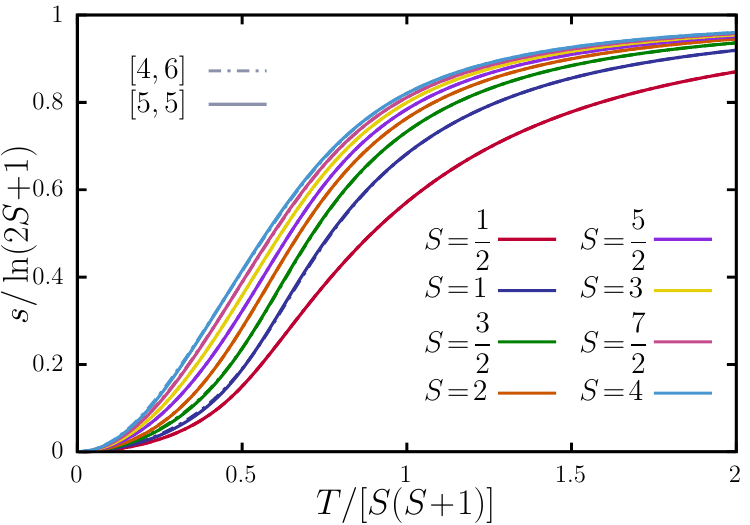}
\includegraphics[width=\columnwidth]{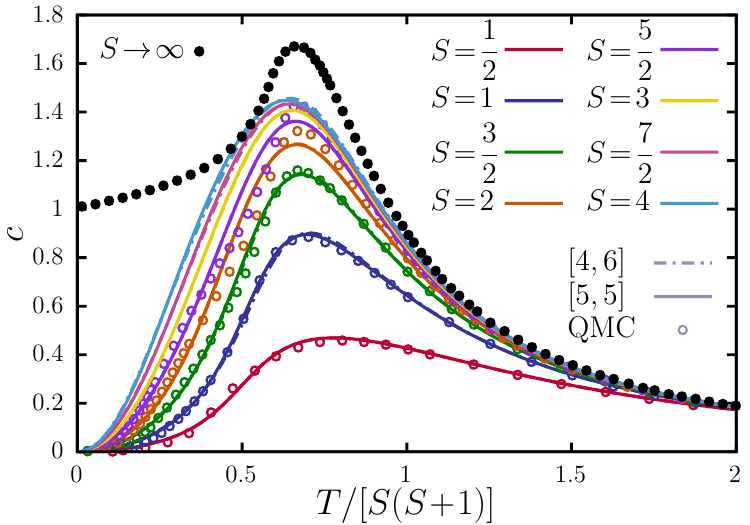}
\caption{Top and bottom panels: $s(T)$ and $c(T)$ for the spin-$S$ square-lattice Heisenberg antiferromagnet within the entropy method (colored lines) and quantum Monte Carlo (colored circles) \cite{Johnston2011}. Classical Monte Carlo data are shown by black filled circles. This figure has to be compared to Fig.~\ref{figure05}.}
\label{figure07} 
\end{center}
\end{figure}

\begin{figure}
\begin{center}
\includegraphics[width=\columnwidth]{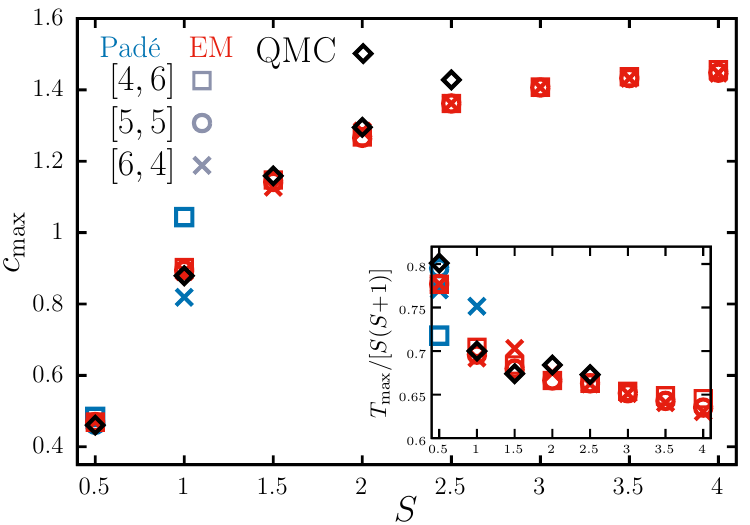}
\caption{Main maximum of the specific heat $c_{\max}=c(T_{\max})$ for the spin-$S$  square-lattice Heisenberg antiferromagnet obtained by various methods [entropy method (red), simple Pad\'{e} approximation (blue), and quantum Monte Carlo (black)]. 
Main panel: $c_{\max}$ versus $S$. Inset: $T_{\max}/[S(S+1)]$ versus $S$.
This figure has to be compared to Fig.~\ref{figure06}.}
\label{figure08} 
\end{center}
\end{figure}

In this appendix, we illustrate applying the entropy-method interpolation to the spin-$S$  square-lattice Heisenberg antiferromagnet -- a nonfrustrated lattice but with the same coordination number 4 as the kagome lattice. We generate HTE series up to 10th order using the Magdeburg code \cite{Schmidt2011,Lohmann2014}, take the values of $e_0$ from Ref.~\cite{Farnell2018}, and set the exponent for power-law specific heat decay as $T\to 0$ to $\alpha=2$. 
In Figs.~\ref{figure07} and \ref{figure08} we present the results similar the ones in Figs.~\ref{figure05} and \ref{figure06}, but now for the spin-$S$ square-lattice Heisenberg antiferromagnet. Besides, we report quantum Monte Carlo simulations data for $S$ up to $5/2$ (colored circles) \cite{Johnston2011}: They agree reasonably well with the entropy-method predictions.
	
Comparing Figs.~\ref{figure07} and \ref{figure05}, one immediately concludes that both $s(T)$ and $c(T)$ curves for the square-lattice case vary very regularly with increasing the spin value $S$. 
At $T/[S(S+1)]=0.3$ only 18\% of the maximum thermal entropy $\ln(2S + 1)$
is realized even for $S=4$ (and less than 5.6\% for $S=1$).
The specific heat curves $c(T)$ has always one maximum; the position of this maximum $T_{\max}$ and its height $c_{\max}=c(T_{\max})$ are predicted consistently by various methods, cf. Figs.~\ref{figure08} and \ref{figure06}. It is noteworthy to mention that simple Pad\'{e} approximants to HTE series fail  to catch the main maximum as $S>1$; therefore, the simple Pade approximations colored in blue in Fig.~\ref{figure08} refer to $S=1/2$ and $S=1$ only. Note also that the peak height $c_{\max}$ is about 2 times higher and occurs at somewhat higher temperatures. Besides, $c(T)$ for $S=4$ is already quite close to such a curve for the classical spin value $S\to\infty$.

\bibliography{kagomeSnew_}

\end{document}